# Critical Success Factors in Generative AI Implementation in Education: A Multi-Vendor Case Study Analysis

**Full research paper**

**Anagi Gamachchi**
Deakin Business School
Deakin University, Melbourne, Australia
a.gamachchi@deakin.edu.au

**Ruwan Nagahawatta**
Sydney International School of Technology and Commerce
Melbourne, Australia
ruwan.t@sistc.edu.au

**Chandima Wickramatunga**
Deakin Business School
Deakin University, Melbourne, Australia
chandima.wickramatunga@deakin.edu.au

**Chintha Kaluarachchi**
Deakin Business School
Deakin University, Melbourne, Australia
c.kaluarachchi@deakin.edu.au

**Kaushalya Nallaperuma**
Deakin Business School
Deakin University, Melbourne, Australia
k.nallaperuma@deakin.edu.au

## Abstract

Generative artificial intelligence (GenAI) is being implemented rapidly across education, yet the conditions supporting successful, responsible, and sustainable implementation remain fragmented. This study examines critical success factors (CSFs) in 78 educational GenAI implementation cases published by OpenAI, Anthropic, Microsoft, and Google Cloud. Using hybrid deductive-inductive qualitative coding, we evaluated 18 literature-derived CSFs and identified additional education-specific conditions. Impact Evaluation, User-Centric Design, and Customisation were the most frequently evidenced established factors. Three candidate education-specific CSFs were identified: Pedagogical Alignment, Change Management and AI Readiness, and Accessible and Equitable Deployment. Sensitivity analyses showed that the leading patterns remained broadly stable across evidence thresholds and vendor compositions, although responsible implementation factors were less consistently disclosed. The study integrates the 21 CSFs into a three-layer architecture comprising Educational Value and Fit, Operational Embedding and Capability, and Responsible and Adaptive Sustainment, providing guidance for institutions, vendors, and policymakers.

# 1 Introduction

The public release of ChatGPT in 2022 accelerated the adoption of generative artificial intelligence (GenAI) across educational settings (Jin et al. 2025; Wang et al. 2024). GenAI systems can produce context-sensitive text, images, code, and feedback in response to natural-language instructions (Achiam et al. 2023). Educational institutions and EdTech organisations now use these systems for personalised learning, educator support, content development, research, student services, and administrative automation (Belkina et al. 2025; Chen et al. 2024).

These applications offer opportunities to improve educational access, responsiveness, operational efficiency, and learning outcomes (Belkina et al. 2025; Liu et al. 2025). However, implementation raises concerns about reliability, institutional integration, educator capability, privacy, bias, transparency, governance, and pedagogical alignment (García-López and Trujillo-Liñán 2025; Hasan 2026; Kaluarachchi et al. 2020; Nagahawatta et al. 2019; Nagahawatta et al. 2025). A technically capable system may fail to produce educational value if it is poorly integrated, inadequately supported, misaligned with user needs, or introduced without appropriate safeguards. Implementation success therefore depends on the conditions under which GenAI is introduced, governed, evaluated, and improved.

Critical success factors (CSFs) provide a useful basis for examining these conditions. Recent research has identified technical robustness, system integration, evidence-based practice, user engagement, ethical safeguards, institutional support, and continuing evaluation as important to educational GenAI implementation (Bacalso et al. 2026; Crompton et al. 2026; Wang and Zhang 2025). However, this knowledge remains distributed across conceptual frameworks, systematic reviews, policy analyses, and individual cases. Limited research has evaluated established CSFs across a multi-vendor corpus of implemented educational cases or examined whether additional education-specific conditions emerge.

Vendor success stories offer a timely source of implementation evidence because institutional GenAI deployment is advancing faster than peer-reviewed case research. These accounts can document implementation processes, partnerships, safeguards, and reported outcomes (Kurnia et al. 2019; Nagahawatta and Warren 2020a; Nagahawatta and Warren. 2020b; Nagahawatta et al. 2022). However, they are strategically curated and generally present implementations positively. Despite their growing influence on institutional decision-making, vendor success stories remain underused as a source for studying GenAI implementation.

This study analyses 78 educational GenAI implementation cases published by OpenAI, Anthropic, Microsoft, and Google Cloud. A hybrid deductive-inductive analysis examines the narrative coverage and evidentiary strength of 18 literature-derived CSFs and identifies five recurring education-specific conditions (Fereday and Muir-Cochrane 2006). Vendor-stratified reporting and sensitivity analyses address differences in publication volume and documentary detail. This study addresses the following research question:

***What critical success factors are evident in vendor success stories of GenAI implementation in education?***

The study makes two contributions. First, it evaluates how 18 literature-derived CSFs are disclosed across a contemporary cross-vendor corpus and integrates three candidate education-specific CSFs into a provisional functional architecture. The architecture explains how reported conditions support educational value and fit, operational embedding, and responsible sustainment. Second, the study identifies vendor disclosure asymmetry and shows how success stories construct implementation success by foregrounding visible value while providing less evidence about responsible sustainment. The resulting framework provides a structured basis for research, institutional review, and future empirical validation.

The remainder of the paper is organised as follows. Section 2 develops the literature-derived CSF framework. Section 3 explains the methodology, Section 4 presents the findings and sensitivity analyses, Section 5 discusses the contributions, and Section 6 concludes and outlines future research.

# 2 Background

This section establishes the conceptual and empirical foundations for the study. It reviews GenAI implementation in education and relevant CSF research, explains the development of the deductive codebook, and considers vendor success stories as implementation narratives before synthesising the research gap.

## 2.1 GenAI Implementation in Education

GenAI is increasingly used in teaching, assessment, student support, research, administration, and educational content development. Unlike conventional educational technologies, GenAI generates context-sensitive outputs and can interact directly with educators and learners. Current applications include personalised tutoring, automated feedback, lesson planning, research assistance, institutional knowledge retrieval, and student services (Belkina et al. 2025; Chen et al. 2024).

Implementation extends beyond the initial decision to adopt a technology. It requires GenAI to be integrated into institutional systems, workflows, governance arrangements, and educational practices. These requirements are particularly important in education because generated outputs can influence learning, assessment, inclusion, academic integrity, and student decision-making. Inaccurate or biased outputs may affect learners directly, while limited transparency can prevent educators and students from evaluating generated content (Baker and Hawn 2022; Fui-Hoon Nah et al. 2023). Educational institutions must therefore balance innovation and efficiency with reliability, privacy, fairness, and educational purpose.

Recent studies show that institutional GenAI implementation requires more than technology access. Important conditions include pedagogical integration, governance maturity, faculty development, institutional infrastructure, equity safeguards, and continuous monitoring (Bacalso et al. 2026; Belkina et al. 2025; Crompton et al. 2026).

## 2.2 Critical Success Factors for GenAI Implementation

Critical success factors are the technological, organisational, human, and governance conditions that require sustained attention for an implementation to achieve its intended objectives. A CSF perspective moves beyond the decision to adopt GenAI and examines the conditions supporting its integration, evaluation, and continued use (Kashiramka et al. 2021; Merhi 2023). Existing research identifies factors concerning technical infrastructure, organisational capability, user needs, and responsible implementation. These factors are operationally interdependent. A reliable system may still fail if it does not align with educator workflows or institutional objectives. Similarly, user-centred design cannot substitute for integration, privacy safeguards, or mechanisms for evaluating educational outcomes. Successful implementation therefore depends on a configuration of complementary conditions rather than a single dominant factor. Recent research has begun to consolidate these requirements. Wang and Zhang (2025) Identify technical robustness, system integration, evidence-based practice, user engagement, ethical considerations, partnerships, and cultural sensitivity as interdependent success factors. Recent reviews and governance frameworks further emphasise infrastructure, institutional support, GenAI literacy, privacy, equitable access, impact evaluation, and continuing policy review (Bacalso et al. 2026; Crompton et al. 2026).

The initial CSF framework was developed through a semi-structured hermeneutic review of AI implementation, educational technology, information systems, and responsible AI research (Boell and Cecez-Kecmanovic 2014). Implementation conditions were extracted iteratively, conceptually overlapping labels were consolidated, and concepts describing technologies, implementation stages, or outcomes rather than enabling conditions were excluded. This process produced 18 literature-derived CSFs, summarised in Table 1.

| Organising cluster | Critical success factors | Representative sources |
| --- | --- | --- |
| Technical and infrastructural | System Integration, Scalability, External Interoperability, Data Security, Model Accuracy and Reliability | Belkina et al. (2025), Wang and Zhang (2025), Bacalso et al. (2026), Hasan (2026) |
| Organisational and implementation | Top Management Support, Strategic Alignment; Impact Evaluation, Continuous Improvement, Training and Knowledge Sharing, Vendor Partnership | Jin et al. (2025), Wang and Zhang (2025), Bacalso et al. (2026), Møgelvang et al. (2025), Crompton et al. (2026) |
| Human-centred implementation | User-Centric Design, User Feedback Loops, Customisation | Belkina et al. (2025), Taheri et al. (2025), Wang and Zhang (2025), Petraki et al. (2026) |
| Responsible implementation | Privacy and Compliance; Transparency, Cultural Inclusivity, Bias Mitigation | An et al. (2025), García-López and Trujillo-Liñán (2025), Crompton et al. (2026), Hasan (2026) |

*Table 1: Literature-derived critical success factors*

The clusters organise the literature synthesis but do not constitute a separate theoretical framework. Empirical analysis was conducted at the level of individual CSFs. The 18 factors formed a deductive codebook rather than a predetermined final model. Each factor was operationalised through a definition, inclusion indicators, exclusion rules, and evidence-strength criteria. Detailed definitions and supporting literature for the 18 deductive CSFs are provided in Appendix A.

Recent studies have advanced understanding of GenAI implementation in education through conceptual frameworks, systematic reviews, institutional policy analyses, and case-based research (An et al. 2025; Bacalso et al. 2026; Belkina et al. 2025; Wang and Zhang 2025). However, limited research has examined how established CSFs are evidenced across a multi-vendor corpus of implemented educational cases. It also remains unclear whether these factors fully capture conditions arising from educational practice. This study addresses this gap by evaluating literature-derived CSFs across vendor implementation narratives while allowing additional education-specific factors to emerge.

## 2.3 Vendor Success Stories and the Research Gap

GenAI implementation is progressing faster than peer-reviewed case research. Vendor success stories therefore provide timely accounts of implementation problems, technological arrangements, partnerships, organisational participation, and reported outcomes (Kurnia et al. 2019). As customer-reference marketing, these stories convey solutions, expertise, and reported value (Jalkala and Salminen 2009; Jalkala and Salminen 2010). Official narratives from OpenAI, Anthropic, Microsoft, and Google Cloud cover K-12 education, higher education, EdTech, and educational services.

However, these documents are promotional and strategically curated. Vendors and participating organisations determine which implementation processes and outcomes to disclose, often emphasising benefits while providing less detail about failures, unresolved risks, resource demands, and internal disagreements (Kurnia et al. 2019; Nagahawatta et al. 2024; Wickramatunga et al. 2022). Differences in publication volume and narrative depth can also make some vendors or implementation conditions appear more prominent than others. Vendor stories cannot therefore be treated as neutral evaluations or a representative sample of educational GenAI adoption.

Their selectivity nevertheless provides evidence of the conditions that vendors and participating organisations publicly associate with successful implementation. This study addresses the research gap by evaluating literature-derived CSFs across a multi-vendor corpus and identifying recurring education-specific conditions. It codes only conditions with affirmative evidence, distinguishes strong from partial evidence, and treats non-coverage as non-disclosure rather than as proof that a factor was absent.

# 3 Methodology

This section explains the study’s research design and analytical procedures. It describes case identification and selection, deductive and inductive coding, CSF consolidation, intercoder reliability and consensus procedures, and the analyses used to address corpus imbalance and assess the robustness of the findings.

## 3.1 Research Design

This study used qualitative document analysis (Bowen 2009) and hybrid deductive-inductive coding to identify CSFs associated with GenAI implementation in education (Azungah 2018; Fereday and Muir-Cochrane 2006). The deductive analysis evaluated whether 18 literature-derived CSFs were evidenced in the cases. The inductive analysis identified recurring implementation conditions not adequately represented by these factors.

The term CSF is retained for continuity with prior literature. In this study, “critical” is an inherited theoretical designation, not a property inferred from narrative frequency. The 18 factors are treated as sensitising propositions about conditions associated with implementation success. The analysis assesses their disclosure and evidentiary strength but does not test causality, rank importance, or determine whether implementation would fail without them. The three inductively derived factors are therefore labelled candidate education-specific CSFs. Their recurrence, distinctiveness, and manageability justify candidate status, not criticality. Vendor stories are strategically produced accounts rather than independent evidence of success (Kurnia et al. 2019). Narrative coverage measures disclosure, not implementation prevalence or effects on success.

## 3.2 Case Identification and Selection

The corpus was constructed from customer stories and implementation narratives published by OpenAI (OpenAI 2026), Anthropic (Anthropic 2026), Microsoft (Microsoft 2026), and Google Cloud (Google 2026) and available up to 01 August 2026. Official repositories and associated customer-story pages were searched using education-related terms, including education, university, school, student, teacher, and EdTech, together with GenAI terms and vendor-specific product names.

The unit of analysis was the implementation case. Multiple pages describing the same organisation, product, and implementation were consolidated to prevent duplicate counting. Cases were included when they: concerned a K-12 institution, higher education institution, education provider, or EdTech organisation, described an implemented use, pilot, or scaling initiative involving GenAI or agentic AI, and provided sufficient evidence about implementation conditions, safeguards, processes, or outcomes to support coding. We excluded generic product descriptions, conceptual announcements, developer documentation, duplicate narratives, non-educational cases, conventional predictive AI applications, and stories without substantive implementation evidence.

The initial evidence register contained 111 narratives. Following deduplication and eligibility screening, 78 cases were included. Twenty narratives were excluded, while 13 remained in the screening register but were omitted because their implementation status, educational relevance, or evidentiary depth could not be established. The unequal number of cases published by each vendor reflects document availability rather than market share or implementation narrative coverage.

## 3.3 Deductive and Inductive Coding and CSF Consolidation

The initial coding frame was developed from the literature synthesis reported in Background. Conceptually overlapping implementation factors were consolidated, and labels that described outcomes rather than enabling conditions were excluded. This process produced 18 initial CSFs: System Integration, User-Centric Design, Scalability, External Interoperability, Data Security, Model Accuracy and Reliability, Top Management Support, Strategic Alignment, Impact Evaluation, Continuous Improvement, Training and Knowledge Sharing, User Feedback Loops, Customisation, Vendor Partnership, Privacy and Compliance, Transparency, Cultural Inclusivity, and Bias Mitigation.

For each CSF, an operational definition, inclusion indicators, exclusion rules, and examples of strong and partial evidence were specified. Each case was scored using a three-point ordinal scale: 0 indicated that the narrative did not evidence the factor; 1 indicated implicit or partial evidence; and 2 indicated explicit and substantive evidence. Importantly, a score of 0 indicates non-disclosure within the vendor narrative and does not demonstrate that the factor was absent from the actual implementation.

Coding decisions required affirmative textual evidence. For example, Vendor Partnership was applied only when a narrative described co-development, implementation support, joint problem-solving, specialised vendor assistance, or a named delivery partnership. It was not applied automatically because a vendor published the story or supplied the underlying technology. Similarly, positive adoption outcomes were not treated as evidence of Model Accuracy and Reliability unless the narrative described evaluation, grounding, validation, error reduction, or other reliability mechanisms. Each positive coding decision was linked to a case-by-code matrix.

Following deductive coding, the cases were examined for recurring implementation conditions that were not adequately represented by the initial codebook. First-cycle open codes were assigned to implementation processes, safeguards, institutional responses, pedagogical conditions, and resource arrangements described in the narratives. Through constant comparison, related open codes were grouped into higher-level candidate categories. These categories were then compared with the 18 deductive CSFs to determine whether they represented distinct implementation conditions or more specific manifestations of existing factors.

An inductively identified category was retained as a candidate education-specific CSF only when it: (1) recurred across multiple cases and more than one vendor or educational context; (2) remained conceptually distinct from the deductive CSFs; (3) described a condition that implementation stakeholders could establish or manage; and (4) did not primarily represent an outcome, benefit, mechanism, or system capability. Categories that did not meet all four criteria remained in the inductive coding record but were excluded from the final architecture. This procedure separated empirical recurrence from candidate-CSF status and prevented categories from being treated as CSFs solely because they recurred.

For example, first-cycle codes concerning teacher-led design, curriculum alignment, assessment fit, and educator judgement were consolidated as Pedagogical Alignment. Comparison with User-Centric Design and Strategic Alignment showed that this category concerned educational validity rather than user workflows or institutional objectives. It was therefore retained as a candidate education-specific CSF. In contrast, codes concerning time, workload, and cost reductions were classified as the implementation benefit Operational Resource Optimisation, while codes concerning immediate learner progress and feedback were classified as the educational capability Real-Time Learning Insights.

## 3.4 Intercoder Reliability and Consensus Coding

Two researchers independently applied the deductive codebook to the 78 cases using the 0–2 ordinal scale (0 = no evidence, 1 = partial, 2 = strong evidence) and jointly identified implementation conditions not captured by the codebook. Coding was completed independently, in NVivo15®, before the matrices were compared. Intercoder reliability was assessed using a linear-weighted Cohen's $\kappa$, appropriate to the ordinal scale, yielding an overall value of 0.82, indicating substantial to almost perfect agreement (Landis and Koch 1977). Reliability was also examined for individual CSFs where sufficient score variation existed. All disagreements were reviewed against the operational definitions and original vendor narratives, discussed by the researchers, and resolved through a recorded consensus score and resolution memo. The consensus matrix, rather than either researcher's initial coding, was used to calculate the reported frequencies. The researchers also jointly reviewed the inductive categories, examining their evidentiary support, recurrence, conceptual boundaries, and potential overlap with the deductive CSFs.

## 3.5 Corpus Imbalance and Robustness Analysis

Because Microsoft contributed 47 of the 78 cases, aggregate frequencies could be influenced by its publication practices and narrative format. The study therefore reports both overall and vendor-stratified frequencies. Vendor-normalised narrative coverage was also calculated by averaging the within-vendor narrative coverage of each CSF so that each vendor contributed equal analytical weight. The OpenAI results were interpreted cautiously because they were based on only four eligible cases.

Three sensitivity analyses were conducted. First, results based on all positive codes (scores of 1 or 2) were compared with results based only on strong evidence (score 2). Second, the analysis was repeated using only cases with moderate or high evidence density. Third, Microsoft cases were removed to assess whether the principal patterns persisted in the remaining corpus. Factors that remained prominent across these analyses were treated as comparatively robust, while factors that changed substantially were identified as vendor-sensitive or disclosure-sensitive.

These procedures reduce the risk of findings reflecting one vendor’s publication volume or reporting conventions, but do not make the corpus statistically representative of educational GenAI implementation. Frequencies indicate patterns in the analysed vendor narratives, not population estimates of CSF coverage or importance. Percentages measure narrative coverage, defined as the proportion of vendor accounts providing affirmative evidence, rather than implementation prevalence, importance, or causal criticality. A score of zero indicates non-disclosure, not confirmed absence. As the factors were inductively derived from vendor narratives, their reliability and validity require independent investigation.

# 4 Findings

The findings first evaluate the 18 literature-derived CSFs and then present the five inductively identified categories through inductive coding. Sensitivity analyses assess whether the main patterns are affected by evidence strength or vendor composition.

## 4.1 Corpus Profile

The final corpus comprised 78 cases: 47 from Microsoft, 14 from Anthropic, 13 from Google Cloud, and four from OpenAI. The cases covered K-12 education, higher education, EdTech, research organisations, and educational services across more than 20 national and global contexts. Applications included teaching assistance, personalised learning, content development, feedback, student services, research support, knowledge retrieval, and administrative automation. The depth of implementation detail varied across the narratives. Some cases described architecture, partnerships, safeguards, and measured outcomes, while others focused mainly on the application and its benefits.

## 4.2 Evidence for the Literature-Derived CSFs

All 18 literature-derived CSFs were reported in at least part of the corpus, but their narrative coverage and evidence strength varied. Table 2 reports strong evidence, partial evidence, total positive cases, and narrative coverage.

| CSF | Strong evidence | Partial evidence | Total cases | Coverage |
| --- | --- | --- | --- | --- |
| Impact Evaluation | 32 | 12 | 44 | 56% |
| User-Centric Design | 36 | 6 | 42 | 54% |
| Customisation | 31 | 6 | 37 | 47% |
| System Integration | 18 | 8 | 26 | 33% |
| Scalability | 15 | 8 | 23 | 29% |
| External Interoperability | 11 | 9 | 20 | 26% |
| Model Accuracy and Reliability | 12 | 7 | 19 | 24% |
| Strategic Alignment | 9 | 8 | 17 | 22% |
| Vendor Partnership | 10 | 7 | 17 | 22% |
| Data Security | 10 | 5 | 15 | 19% |
| Continuous Improvement | 10 | 5 | 15 | 19% |
| Top Management Support | 6 | 8 | 14 | 18% |
| Privacy and Compliance | 9 | 5 | 14 | 18% |
| Cultural Inclusivity | 8 | 6 | 14 | 18% |
| Training and Knowledge Sharing | 7 | 6 | 13 | 17% |
| User Feedback Loops | 7 | 6 | 13 | 17% |
| Transparency | 7 | 6 | 13 | 17% |
| Bias Mitigation | 0 | 2 | 2 | 3% |

*Table 2: Narrative coverage of literature-derived CSFs*

Impact Evaluation, User-Centric Design, and Customisation were the most frequently evidenced factors. Impact Evaluation appeared in 44 cases through reported learning outcomes, time savings, service performance, satisfaction, or implementation reach. Rising Academies reported a 0.3 standard-deviation learning effect and use across more than 150,000 students (ANT-RISING), while Brisbane Catholic Education reported average educator savings of 9.3 hours per week (MS-BCE). These outcomes demonstrate how vendors establish implementation value, although they were not independently verified by this study.

User-Centric Design appeared in 42 cases. Implementations commonly addressed educator workflows, learner characteristics, conversational access, multimodality, or personalised assistance. For example, Arco Educação used a teacher-led co-creation process to develop its lesson-planning assistant (OAI-ARCO). Customisation appeared in 37 cases and included adaptation to institutional knowledge, curricula, disciplines, learner proficiency, or local workflows. The University of Sydney, for example, enabled faculty to develop chatbots for locally defined activities such as onboarding, feedback, and career simulation (MS-USYD). Together, these factors show that implementation was commonly presented as adaptation to identifiable users and contexts.

Technical factors received moderate coverage. System Integration appeared in 26 cases, Scalability in 23, External Interoperability in 20, and Model Accuracy and Reliability in 19. Integration involved institutional data, knowledge repositories, learning environments, or operational workflows. Scalability was evidenced through large user populations, multi-institutional deployment, or movement from pilot to wider use. SchoolAI reported use across one million classrooms (OAI-SCHOOLAI), while Arco Educação described expansion from a 50-school pilot towards approximately 600 schools (OAI-ARCO). Furthermore, Rising Academies reported use across more than 150,000 students (ANT-RISING). Large potential markets or general references to cloud deployment were not sufficient for this code. However, many narratives reported positive outcomes without explaining how model reliability was evaluated.

Organisational conditions were less visible. Strategic Alignment and Vendor Partnership each appeared in 17 cases, while Top Management Support appeared in 14. Continuous Improvement appeared in 15 cases, and Training and Knowledge Sharing and User Feedback Loops each appeared in 13. Strong evidence included executive sponsorship, structured professional development, phased pilots, user testing, and feedback-informed refinement. Lower coverage indicates vendor narratives focus more on applications and benefits than on organisational capabilities needed to sustain them.

Responsible implementation factors were also under-disclosed. Data Security appeared in 15 cases, Privacy and Compliance and Cultural Inclusivity each appeared in 14, and Transparency appeared in 13. Evidence included protected environments, access controls, private deployment, regulatory alignment, locally relevant content, source visibility, and disclosure of system limitations. Bias Mitigation appeared in only two cases, neither with strong evidence. This does not show that bias was ignored in practice. It shows that explicit bias assessment or mitigation was rarely disclosed in the narratives.

Overall, vendor stories most frequently evidenced measurable value, user adaptation, and contextual customisation. Technical integration and scaling received moderate attention, while organisational capability-building and responsible implementation were less visible.

## 4.3 Classification of Inductively Identified Categories

The inductive analysis identified five recurring categories that were not represented as distinct factors in the initial 18-CSF framework. Table 3 reports their coverage and final classification. The category-status assessment examined whether each category represented an implementation condition rather than an outcome, benefit, mechanism, or system capability. Three categories met the criteria for classification as candidate education-specific CSFs: Pedagogical Alignment, Change Management and AI Readiness, and Accessible and Equitable Deployment. Operational Resource Optimisation was classified as an implementation benefit, while Real-Time Learning Insights was classified as an educational capability.

| Inductively identified category | Strong evidence | Partial evidence | Total cases | Coverage | Final classification |
| --- | --- | --- | --- | --- | --- |
| Pedagogical Alignment | 25 | 9 | 34 | 44% | Candidate CSF |
| Change Management and AI Readiness | 15 | 6 | 21 | 27% | Candidate CSF |
| Accessible and Equitable Deployment | 13 | 8 | 21 | 27% | Candidate CSF |
| Operational Resource Optimisation | 27 | 1 | 28 | 36% | Implementation benefit |
| Real-Time Learning Insights | 8 | 6 | 14 | 18% | Educational capability |

*Table 3: Narrative coverage and classification of inductively identified categories*

Pedagogical Alignment concerned alignment with learning objectives, instructional practices, assessment, and educator judgement. It differed from User-Centric Design and Strategic Alignment because it addressed educational validity rather than user needs or institutional objectives. Change Management and AI Readiness concerned institutional preparation, stakeholder participation, staged adoption, and cultural acceptance. It extended beyond Training and Knowledge Sharing and Top Management Support by addressing the organisational transition required to embed GenAI. Accessible and Equitable Deployment concerned practical access across differences in disability, location, infrastructure, language, and institutional resources. It differed from Cultural Inclusivity, which addressed contextual relevance, and Scalability, which addressed implementation capacity.

Operational Resource Optimisation described reported benefits such as reduced workload, cost, or service time. Real-Time Learning Insights described the capability to provide timely information about learner progress or needs. Neither represented a condition that stakeholders must establish or manage. They were therefore excluded from the final CSF architecture but retained in the inductive findings.

These classifications distinguish recurring categories from candidate CSFs. They do not establish that the retained factors caused implementation success.

## 4.4 Robustness and Vendor Sensitivity

Four sensitivity tests examined whether the findings were driven by partial evidence, thin narratives, or Microsoft’s numerical dominance. Table 4 summarises the leading deductive CSFs under each analytical condition.

| Analytical condition | Cases | CSFs with the highest narrative coverage |
| --- | --- | --- |
| All positive evidence | 78 | Impact Evaluation 56%, User-Centric Design 54%, Customisation 47% |
| Strong evidence only | 78 | User-Centric Design 46%, Impact Evaluation 41%, Customisation 40% |
| Microsoft excluded | 31 | User-Centric Design 74%, Impact Evaluation 71%, Customisation 61%, Scalability 58% |
| Moderate and high-evidence cases | 32 | Impact Evaluation 81%, User-Centric Design 75%, Customisation 69%, Scalability 66% |
| Vendor-normalised narrative coverage | Four vendors | Impact Evaluation 70%, User-Centric Design 66%, Customisation 54%, Scalability 53% |

*Table 4: Sensitivity of Narrative Coverage Patterns (Note: Complete sensitivity results are provided in Appendix B.)*

The main disclosure pattern remained stable across all tests. Impact Evaluation, User-Centric Design, and Customisation consistently had high narrative coverage. Scalability increased when Microsoft was excluded and in evidence-rich cases, indicating that Microsoft’s concise narratives reduced aggregate coverage without producing the main pattern.

Responsible implementation factors also increased in these tests. Data Security rose from 19% overall to 44% in evidence-rich cases, while Privacy and Compliance and Transparency each rose to 41%. Bias Mitigation remained rarely disclosed.

Among the candidate education-specific CSFs, Pedagogical Alignment showed the most stable pattern, increasing from 44% overall to 61% without Microsoft and 63% in evidence-rich cases. Accessible and Equitable Deployment and Change Management and AI Readiness also remained recurrent. Appendix B reports the two reclassified categories separately. Overall, the results support the main disclosure patterns while showing that documentary detail and vendor composition affect narrative coverage.

# 5 Discussion

This section interprets the reported implementation conditions in relation to existing CSF research. It examines the education-specific candidate factors, the disclosure imbalance across vendor narratives, and the functional relationships among the three layers while maintaining the distinction between narrative coverage and causal criticality.

## 5.1 Educational Fit as a Domain-Specific Condition of GenAI Implementation

The findings show that GenAI implementation in education is shaped most visibly by the interaction of demonstrable value, user adaptation, and contextual fit. Impact Evaluation, User-Centric Design, and Customisation remained the leading deductive CSFs across the main and sensitivity analyses. This pattern suggests that vendor narratives establish implementation success primarily by showing that GenAI produces observable benefits and can be adapted to a defined educational context. It is consistent with research that emphasises user-centred and context-sensitive GenAI design (Belkina et al. 2025; Chen et al. 2024).

The emergence of Pedagogical Alignment extends this argument. User-centred design establishes whether a system fits user needs and workflows, while Pedagogical Alignment concerns whether its use supports learning objectives, instructional strategies, assessment practices, and educator judgement. The distinction is important because a system can be usable and personalised without being educationally appropriate. Recent reviews similarly emphasise that GenAI must be integrated according to pedagogical principles rather than technical capability alone (Bacalso et al. 2026; Qian 2025). Pedagogical Alignment was the most consistently disclosed candidate education-specific CSF, supporting its treatment as a distinct candidate factor.

Change Management and AI Readiness and Accessible and Equitable Deployment broaden this educational perspective. The former shows that implementation involves institutional transition, stakeholder participation, and staged experimentation. These requirements are also evident in recent research on educator readiness and institutional support (Møgelvang et al. 2025; Petraki et al. 2026; Taheri et al. 2025). The latter directs attention to how GenAI capabilities and benefits are distributed across learner groups and educational settings consistent with recent research on accessibility, inclusion, and inequitable access (Bacalso et al. 2026; Khlaif et al. 2025).

The inductive analysis also identified Real-Time Learning Insights as an educational capability and Operational Resource Optimisation as an implementation benefit. These categories describe what GenAI enables or produces rather than conditions for implementation. They were therefore excluded from the functional architecture.

## 5.2 Vendor Disclosure Asymmetry

The analysis also reveals a consistent imbalance between the factors used to demonstrate value and those associated with responsible implementation. Vendor narratives frequently reported time savings, learning improvements, personalisation, engagement, and implementation reach. In contrast, privacy, transparency, cultural inclusivity, and bias mitigation were much less frequently evidenced. Bias Mitigation was particularly uncommon and received no strong-evidence scores.

The sensitivity analyses show that some of this difference reflects narrative depth. Security, privacy, and transparency became more visible when the analysis excluded Microsoft or focused on evidence-rich cases. Nevertheless, they remained less prominent than value demonstration and user adaptation. This pattern should not be interpreted as proof that institutions failed to address responsible implementation. Instead, it identifies a disclosure asymmetry in how successful GenAI implementation is publicly represented.

This disclosure asymmetry has both empirical and practical importance. Vendor stories help shape institutional expectations about what successful implementation involves. When narratives emphasise productivity and personalisation but provide limited information about bias assessment, transparency, privacy controls, or human oversight, they may create an incomplete implementation template for prospective adopters. The findings therefore extend the treatment of vendor stories beyond their role as implementation evidence. They also function as strategic sense-giving documents that foreground some implementation conditions while making others comparatively invisible (Kurnia et al. 2019).

Responsible implementation factors should not be removed from the framework because of their low narrative coverage. Narrative coverage does not rank implementation importance. High coverage may reflect the promotional value of reporting measurable outcomes, personalisation, or scale, while low coverage may reflect non-disclosure. Limited narrative coverage does not reduce the normative importance of Privacy and Compliance, Transparency, Bias Mitigation, and human oversight, which prior research identifies as important to responsible educational GenAI implementation (Bacalso et al. 2026; Crompton et al. 2026). The frequency results therefore identify patterns of public emphasis, not a hierarchy of criticality.

## 5.3 Synthesis: A Functional Architecture of Educational GenAI Implementation

Existing CSF and educational GenAI research identify relevant technological, organisational, pedagogical, and governance factors but generally examines them separately or presents them as collections of adoption and implementation considerations (Bacalso et al. 2026; Qian 2025; Taheri et al. 2025). Building on these findings, this study synthesises these conditions through a functional architecture that explains how reported implementation conditions address three connected problems: establishing educational legitimacy, embedding intended value in institutional practice, and maintaining responsible implementation over time. The resulting architecture therefore moves beyond an expanded CSF list by providing a functional explanation of how these conditions relate within educational GenAI implementation. Educational Value and Fit concerns whether GenAI use is justified by an educational need and aligned with users, pedagogy, institutional objectives, and observable value. Operational Embedding and Capability concerns whether that intended value can be translated into supported institutional practice through integration, infrastructure, leadership, skills, partnerships, and organisational transition. Responsible and Adaptive Sustainment concerns whether implementation can remain reliable, secure, transparent, equitable, and responsive as technologies and uses change.

| Layer | Theoretical function | Implementation problem addressed | Associated factors |
| --- | --- | --- | --- |
| Educational Value and Fit | Establishes the educational legitimacy and intended value of GenAI use | Whether the implementation addresses a valid educational need and supports defensible practice | User-Centric Design; Strategic Alignment; Impact Evaluation; Customisation; *Pedagogical Alignment* |
| Operational Embedding and Capability | Translates intended value into supported institutional practice | Whether GenAI can be integrated, scaled, resourced, and incorporated into organisational routines | System Integration; Scalability; External Interoperability; Top Management Support; Training and Knowledge Sharing; Vendor Partnership; *Change Management and AI Readiness* |
| Responsible and Adaptive Sustainment | Maintains trustworthiness, equity, and responsiveness over time | Whether the implementation can remain reliable, secure, transparent, inclusive, and adaptable | Data Security; Model Accuracy and Reliability; Continuous Improvement; User Feedback Loops; Privacy and Compliance; Transparency; Cultural Inclusivity; Bias Mitigation; *Accessible and Equitable Deployment* |

*Table 5: Functional architecture of reported implementation conditions (Note: Italicised factors are candidate education-specific CSFs; others are literature-derived CSFs. The architecture organises reported implementation conditions but does not determine their causal importance.)*

The architecture also explains functional relationships among the three layers, which are complementary and recursive rather than sequential. Educational Value and Fit specifies the educational purpose, intended users, and the criteria by which value is judged; Operational Embedding and Capability translates that purpose into institutional practice through systems, resources, skills, leadership, and organisational routines; and Responsible and Adaptive Sustainment constrains and updates both functions through safeguards, evaluation, and feedback. Because evidence generated during operation can prompt institutions to revise educational objectives, implementation arrangements, or safeguards, a weakness in one function constrains the others: educational fit without operational embedding may produce a useful but isolated pilot; operational embedding without educational fit may produce a technically functional system that does not support defensible educational practice; and educational fit and operational embedding without responsible sustainment may produce short-term benefits weakened by reliability, privacy, transparency, or equity failures. Together, the three functions position implementation as a configuration of educational legitimacy, institutional enactment, and continuing assurance.

The three-candidate education-specific CSFs refine this architecture. Pedagogical Alignment establishes educational legitimacy beyond general user or strategic alignment. Change Management and AI Readiness explain the organisational transition between initial adoption and routine use. Accessible and Equitable Deployment addresses the distribution of access and benefit rather than only cultural adaptation or technical scale. Together, these factors specify education-specific conditions arising from the pedagogical and equity obligations of educational institutions.

Because the evidence consists of vendor narratives, the architecture should be treated as a provisional framework rather than a causal model. It organises the implementation conditions that vendors publicly associate with successful cases and provides relationships for future testing through independent studies that compare successful, unsuccessful, and discontinued implementations.

# 6 Conclusion and Future Research

This study examined the implementation factors reported across 78 vendor accounts of educational GenAI implementation. Impact Evaluation, User-Centric Design, and Customisation had the highest narrative coverage among the literature-derived CSFs. The inductive analysis identified three candidate education-specific CSFs: Pedagogical Alignment, Change Management and AI Readiness, and Accessible and Equitable Deployment. Operational Resource Optimisation was classified as an implementation benefit, while Real-Time Learning Insights was classified as an educational capability.

The study integrates the 18 literature-derived and three candidate education-specific CSFs into a functional architecture. Educational Value and Fit establishes the educational legitimacy and intended value of GenAI use. Operational Embedding and Capability translates that value into supported institutional practice. Responsible and Adaptive Sustainment maintains reliability, security, transparency, equity, and responsiveness over time. These functions are complementary and recursive. Evaluation and feedback can require institutions to revise educational objectives, implementation arrangements, or safeguards.

Theoretically, the study extends CSF research to educational GenAI implementation by identifying three candidate education-specific factors for further investigation. It also highlights vendor disclosure asymmetry, with narratives frequently reporting measurable value, user adaptation, and customisation but providing less evidence about responsible sustainment. This asymmetry reflects reporting practices rather than the actual importance or presence of particular factors. Practically, the proposed architecture provides educational institutions with a framework for reviewing GenAI initiatives across educational fit, operational readiness, and responsible sustainment, including areas that vendor narratives may underreport. It should be used to guide implementation reviews rather than rank CSFs, with wider deployment informed by consideration of all three functions.

The study is limited by its reliance on curated vendor narratives, unequal vendor representation, and variation in documentary detail. It identifies reported implementation conditions but cannot determine their prevalence in practice or causal importance to success. OpenAI contributed only four cases, so its within-vendor estimates are unstable, and individual cases cannot support vendor-level conclusions. The architecture and candidate CSFs, particularly the three inductively derived factors, require independent validation. Future research should examine successful, unsuccessful, and discontinued implementations using interviews, institutional records, comparative cases, and longitudinal designs. Such research can test relationships among the three functions and determine when particular CSFs influence implementation outcomes.

# References

Achiam, J., Adler, S., Agarwal, S., Ahmad, L., Akkaya, I., Aleman, F. L., Almeida, D., Altenschmidt, J., Altman, S., and Anadkat, S. 2023. "Gpt-4 Technical Report," *arXiv preprint arXiv:2303.08774*).

An, Y., Yu, J. H., and James, S. 2025. "Investigating the Higher Education Institutions’ Guidelines and Policies Regarding the Use of Generative Ai in Teaching, Learning, Research, and Administration," *International Journal of Educational Technology in Higher Education* (22:1), p. 10.

Anthropic. 2026. "Meet the Teams Building What’s Next." 2026, from https://claude.com/customers?fcdaa149_sort_date=desc&38d7aa68_sort_date=desc

Azungah, T. 2018. "Qualitative Research: Deductive and Inductive Approaches to Data Analysis," *Qualitative research journal* (18:4), pp. 383–400.

Bacalso, F. D., Villamor, F. E., Paclipan, C. P., Orquia, C. J. B., Rendon, I. P., Albiso, A. T., and Himang, C. M. 2026. "Institutional Approaches to Generative Ai Management in Higher Education: A Systematic Review," *Frontiers in Education*: Frontiers Media SA, p. 1814426.

Baker, R. S., and Hawn, A. 2022. "Algorithmic Bias in Education," *International Journal of Artificial Intelligence in Education* (32:4), pp. 1052–1092.

Belkina, M., Daniel, S., Nikolic, S., Haque, R., Lyden, S., Neal, P., Grundy, S., and Hassan, G. M. 2025. "Implementing Generative Ai (Genai) in Higher Education: A Systematic Review of Case Studies," *Computers and Education: Artificial Intelligence* (8), p. 100407.

Boell, S. K., and Cecez-Kecmanovic, D. 2014. "A Hermeneutic Approach for Conducting Literature Reviews and Literature Searches," *Communications of the Association for information Systems*).

Bowen, G. A. 2009. "Document Analysis as a Qualitative Research Method," *Qualitative Research Journal* (9:2), pp. 27–40.

Chen, X., Hu, Z., and Wang, C. 2024. "Empowering Education Development through Aigc: A Systematic Literature Review," *Education and Information Technologies* (29:13), pp. 17485–17537.

Crompton, H., Burke, D., Nickel, C., Bozkurt, A., Miao, F., Sharples, M., Greene, J. A., Parsons, D., Gill-Simmen, L., and Edmett, A. 2026. "Governing Generative Ai in Higher Education: A Global Delphi Study on Policy and Practice," *International Journal of Educational Technology in Higher Education* (23:1), p. 21.

Du, H., Zhang, R., Niyato, D., Kang, J., Xiong, Z., Kim, D. I., Shen, X., and Poor, H. V. 2023. "Exploring Collaborative Distributed Diffusion-Based Ai-Generated Content (Aigc) in Wireless Networks," *Ieee network* (38:3), pp. 178–186.

Fereday, J., and Muir-Cochrane, E. 2006. "Demonstrating Rigor Using Thematic Analysis: A Hybrid Approach of Inductive and Deductive Coding and Theme Development," *International journal of qualitative methods* (5:1), pp. 80–92.

Fidan, M., and Gencel, N. 2022. "Supporting the Instructional Videos with Chatbot and Peer Feedback Mechanisms in Online Learning: The Effects on Learning Performance and Intrinsic Motivation," *Journal of Educational Computing Research* (60:7), pp. 1716–1741.

Fui-Hoon Nah, F., Zheng, R., Cai, J., Siau, K., and Chen, L. 2023. "Generative Ai and Chatgpt: Applications, Challenges, and Ai-Human Collaboration," *Journal of Information Technology Case and Application Research* (25:3), pp. 277–304.

García-López, I. M., and Trujillo-Liñán, L. 2025. "Ethical and Regulatory Challenges of Generative Ai in Education: A Systematic Review," *Frontiers in Education*: Frontiers, p. 1681252.

Google. 2026. "The World's Leading Innovators Build with Gemini Enterprise." from https://cloud.google.com/customers

Hasan, M. U. 2026. "Hard to Find, Harder to Understand: Examining Transparency in Educational Generative Ai," *AI & SOCIETY*), pp. 1–18.

Jalkala, A., and Salminen, R. T. 2009. "Communicating Customer References on Industrial Companies' Web Sites," *Industrial marketing management* (38:7), pp. 825–837.

Jalkala, A., and Salminen, R. T. 2010. "Practices and Functions of Customer Reference Marketing—Leveraging Customer References as Marketing Assets," *Industrial Marketing Management* (39:6), pp. 975–985.

Jin, Y., Yan, L., Echeverria, V., Gašević, D., and Martinez-Maldonado, R. 2025. "Generative Ai in Higher Education: A Global Perspective of Institutional Adoption Policies and Guidelines," *Computers and Education: Artificial Intelligence* (8), p. 100348.

Kaluarachchi, C., Nagahawatta, R., & Warren, M. (2020). Sri Lankan Politics and social media participation. A case study of the Presidential Election 2019. In Societal Challenges in the Smart Society (pp. 191-200). Universidad de La Rioja.

Kashiramka, S., Sagar, M., Dubey, A. K., and Mehndiratta, A. 2021. "Csfs for Next Generation Technical Education Institutions," *Benchmarking: An International Journal* (28:5), pp. 1605–1621.

Khlaif, Z. N., Alshakhshir, R., Hamamra, B., and Joma, A. 2025. "Reimagining Inclusive Education: The Assistive Power of Generative Ai in Promoting Accessibility and Equity," *British Journal of Visual Impairment*), p. 02646196251382469.

Kurnia, S., Linden, T., and Huang, G. 2019. "A Hermeneutic Analysis of Critical Success Factors for Enterprise Systems Implementation by Smes," *Enterprise Information Systems* (13:9), pp. 1195–1216.

Landis, J. R., and Koch, G. G. 1977. "The Measurement of Observer Agreement for Categorical Data," *Biometrics* (33:1), pp. 159–174.

Li, X., Zheng, H., Chen, J., Zong, Y., and Yu, L. 2024. "User Interaction Interface Design and Innovation Based on Artificial Intelligence Technology," *Journal of Theory and Practice of Engineering Science* (4:03), pp. 1–8.

Lian, Y., Tang, H., Xiang, M., and Dong, X. 2024. "Public Attitudes and Sentiments toward Chatgpt in China: A Text Mining Analysis Based on Social Media," *Technology in Society* (76), p. 102442.

Liu, X., Guo, B., He, W., and Hu, X. 2025. "Effects of Generative Artificial Intelligence on K-12 and Higher Education Students’ Learning Outcomes: A Meta-Analysis," *Journal of Educational Computing Research* (63:5), pp. 1249–1291.

Merhi, M. I. 2023. "An Evaluation of the Critical Success Factors Impacting Artificial Intelligence Implementation," *International Journal of Information Management* (69), p. 102545.

Microsoft. 2026. "Learn How Organizations Are Achieving More with Microsoft." from https://www.microsoft.com/en-au/customers/

Møgelvang, A., Cipriani, E., and Grassini, S. 2025. "Generative Ai in Action: Acceptance and Use among Higher Education Staff Pre-and Post-Training," *Technology, Knowledge and Learning*), pp. 1–27.

Nagahawatta, R. (2024). Critical security and privacy related factors influencing the adoption of cloud computing in Australian small and medium-sized enterprises (Doctoral dissertation, RMIT University).

Nagahawatta, R., Kaluarachchi, C., Warren, M., & Sedera, D. (2022). Strategic use of social media in COVID-19 pandemic. Pandemic management by Sri Lankan leaders and health organisations using the CERC model.

Nagahawatta, R., Warren, M., & Yeoh, W. (2019). Ethical issues relating to cyber security in Australian SMEs. In Proceedings of the 8th Australian Institute of Computer Ethics Conference (AICE 2019) (pp. 71-76).

Nagahawatta, R., & Warren, M. (2020a). Key security and privacy related factors influencing the use of cloud computing in SMEs. In proceedings of the ICIS 2020 SIGSEC: Workshop on Information Security & Privacy.

Nagahawatta, R., & Warren, M. (2020b). Code of ethical practice and cyber security of cloud context: a study perspective of IT authorities in SMEs. In Conference of the Australasian Institute of Computer Ethics (pp. 18-27).

Nagahawatta, R., Warren, M., Salzman, S., & Lokuge, S. (2025). Cyber security in the context of cloud computing: An empirical study of Australian SMEs. In Critical Phishing Defense Strategies and Digital Asset Protection (pp. 271-294). IGI Global Scientific Publishing.

OpenAI. 2026. "Stories." from https://openai.com/stories/

Papagiannidis, E., Mikalef, P., and Conboy, K. 2025. "Responsible Artificial Intelligence Governance: A Review and Research Framework," *The Journal of Strategic Information Systems* (34:2), p. 101885.

Petraki, E., Chapman, B. L., and Ross, A. S. 2026. "Readiness and Adoption of Generative Ai in K-12 Education: Perspectives from Australian Teachers," *Education and Information Technologies*), pp. 1–24.

Qian, Y. 2025. "Pedagogical Applications of Generative Ai in Higher Education: A Systematic Review of the Field," *TechTrends* (69:5), pp. 1105–1120.

Taheri, R., Nazemi, N., Pennington, S. E., Clark, J. A., and Dadgostari, F. 2025. "Factors Influencing Educators' Ai Adoption: A Grounded Meta-Analysis Review," *Computers and Education: Artificial Intelligence*), p. 100464.

Wang, J., and Zhang, C. 2025. "Aiming to Enhance Higher Education Practice through Generative Ai Integration: A Theoretical Exploration of Critical Success Factors," *Sage Open* (15:2), p. 21582440251342464.

Wang, S., Wang, F., Zhu, Z., Wang, J., Tran, T., and Du, Z. 2024. "Artificial Intelligence in Education: A Systematic Literature Review," *Expert Systems with Applications* (252), p. 124167.

Wickramatunga, C. A., Dewapriya, D., and Terziovski, M. 2022. "What Is an Erp (Now)? Extending the Cumulative Tradition of Research on Enterprise Resource Planning Systems through an Archival Analysis from 2013 to 2021,").

# Appendix A: Literature-Derived Critical Success Factors

Appendix A provides detailed definitions and representative sources for the 18 literature-derived CSFs summarised in Table A1. The factors are grouped into four organising clusters used to structure the literature synthesis. Coding and analysis were conducted at the level of the individual CSFs.

| Organising cluster | Critical success factor | Meaning within GenAI implementation | Representative sources |
| --- | --- | --- | --- |
| Technical and infrastructural | System Integration | Integration of GenAI with institutional data, information systems, knowledge repositories, learning environments, and operational workflows | Belkina et al. (2025), Wang and Zhang (2025), Crompton et al. (2026) |
| | Scalability | Capacity to support growth in users, workloads, institutions, applications, and content volumes without unacceptable reductions in performance, quality, or cost efficiency | Bacalso et al. (2026), Du et al. (2023), Wang and Zhang (2025) |
| | External Interoperability | Ability to operate across external platforms, applications, communication channels, tools, and services | Belkina et al. (2025), Wang and Zhang (2025) |
| | Data Security | Protection of institutional, educational, and user data from unauthorised access, disclosure, misuse, alteration, or loss | An et al. (2025), Bacalso et al. (2026), Crompton et al. (2026) |
| | Model Accuracy and Reliability | Dependability, correctness, consistency, grounding, and validation of GenAI outputs and system performance | Belkina et al. (2025), García-López and Trujillo-Liñán (2025), Hasan (2026) |
| Organisational and implementation | Top Management Support | Senior leadership commitment, sponsorship, resource provision, governance participation, and visible support for GenAI implementation | Jin et al. (2025), Bacalso et al. (2026), Crompton et al. (2026) |
| | Strategic Alignment | Alignment between GenAI initiatives and institutional priorities, educational objectives, operational requirements, and longer-term strategy | Jin et al. (2025), Wang and Zhang (2025), Crompton et al. (2026) |
| | Impact Evaluation | Systematic assessment of learning, adoption, engagement, efficiency, service quality, and organisational outcomes associated with GenAI implementation | Belkina et al. (2025), Liu et al. (2025), Crompton et al. (2026) |
| | Continuous Improvement | Iterative refinement of GenAI systems, prompts, safeguards, workflows, policies, and implementation practices in response to evidence and changing conditions | An et al. (2025), Bacalso et al. (2026), Crompton et al. (2026) |
| | Training and Knowledge Sharing | Development and dissemination of the knowledge, skills, AI literacy, and implementation capability required by educators, learners, administrators, and leaders | Møgelvang et al. (2025), Taheri et al. (2025), Petraki et al. (2026), Crompton et al. (2026) |
| | Vendor Partnership | Substantive collaboration, co-development, implementation assistance, specialist support, and continuing problem-solving involving vendors or delivery partners | Lian et al. (2024), Wang and Zhang (2025) |
| Human-centred implementation | User-Centric Design | Design aligned with the capabilities, needs, workflows, interaction expectations, and practical contexts of intended users | Li et al. (2024), Belkina et al. (2025), Wang and Zhang (2025), Taheri et al. (2025) |
| | User Feedback Loops | Mechanisms through which educators, learners, administrators, and other users evaluate the implementation and inform system or process refinement | Fidan and Gencel (2022), Wang and Zhang (2025), (Crompton et al. 2026) |
| | Customisation | Adaptation of GenAI content, functionality, interfaces, knowledge sources, or workflows to institutional, disciplinary, educator, and learner needs | Chen et al. (2024), Belkina et al. (2025), (Wang and Zhang 2025) |
| Responsible implementation | Privacy and Compliance | Alignment with privacy obligations, informed consent requirements, institutional policies, data-protection standards, and applicable regulatory requirements | An et al. (2025), García-López and Trujillo-Liñán (2025),Crompton et al. (2026), Hasan (2026) |
| | Transparency | Availability of clear information about GenAI operation, data use, evidence sources, generated outputs, limitations, risks, and the role of AI in an interaction or decision | An et al. (2025), Crompton et al. (2026), Hasan (2026) |
| | Cultural Inclusivity | Accommodation of linguistic, cultural, religious, age-related, socioeconomic, and contextual diversity in GenAI design and implementation | Wang and Zhang (2025), García-López and Trujillo-Liñán (2025), Crompton et al. (2026) |
| | Bias Mitigation | Identification, assessment, monitoring, and reduction of discriminatory, exclusionary, or systematically skewed GenAI outputs and outcomes | García-López and Trujillo-Liñán (2025), Papagiannidis et al. (2025), Crompton et al. (2026) |

*Table A1. Detailed literature-derived critical success factors*

# Appendix B: Complete sensitivity analysis of narrative coverage

Appendix B reports the complete sensitivity results underlying Section 4.4. The analyses examine whether CSF narrative coverage is affected by evidence strength, documentary depth, or Microsoft’s numerical dominance.

| CSF | All positive evidence, n (%) | Strong evidence only, n (%) | Microsoft excluded, n (%) | Evidence-rich cases, n (%) | Vendor-normalised narrative coverage |
| --- | --- | --- | --- | --- | --- |
| System Integration | 26 (33%) | 18 (23%) | 15 (48%) | 20 (63%) | 47% |
| User-Centric Design | 42 (54%) | 36 (46%) | 23 (74%) | 24 (75%) | 66% |
| Scalability | 23 (29%) | 15 (19%) | 18 (58%) | 21 (66%) | 53% |
| External Interoperability | 20 (26%) | 11 (14%) | 11 (35%) | 16 (50%) | 34% |
| Data Security | 15 (19%) | 10 (13%) | 11 (35%) | 14 (44%) | 31% |
| Model Accuracy and Reliability | 19 (24%) | 12 (15%) | 14 (45%) | 18 (56%) | 42% |
| Top Management Support | 14 (18%) | 6 (8%) | 11 (35%) | 12 (38%) | 31% |
| Strategic Alignment | 17 (22%) | 9 (12%) | 9 (29%) | 9 (28%) | 34% |
| Impact Evaluation | 44 (56%) | 32 (41%) | 22 (71%) | 26 (81%) | 70% |
| Continuous Improvement | 15 (19%) | 10 (13%) | 12 (39%) | 14 (44%) | 33% |
| Training and Knowledge Sharing | 13 (17%) | 7 (9%) | 6 (19%) | 6 (19%) | 24% |
| User Feedback Loops | 13 (17%) | 7 (9%) | 11 (35%) | 12 (38%) | 30% |
| Customisation | 37 (47%) | 31 (40%) | 19 (61%) | 22 (69%) | 54% |
| Vendor Partnership | 17 (22%) | 10 (13%) | 12 (39%) | 14 (44%) | 38% |
| Privacy and Compliance | 14 (18%) | 9 (12%) | 10 (32%) | 13 (41%) | 29% |
| Transparency | 13 (17%) | 7 (9%) | 11 (35%) | 13 (41%) | 30% |
| Cultural Inclusivity | 14 (18%) | 8 (10%) | 7 (23%) | 9 (28%) | 25% |
| Bias Mitigation | 2 (3%) | 0 (0%) | 2 (6%) | 2 (6%) | 8% |

*Table B1. Complete sensitivity analysis of narrative coverage - Literature-derived CSFs*

| Inductively Identified Categories | All positive evidence, n (%) | Strong evidence only, n (%) | Microsoft excluded, n (%) | Evidence-rich cases, n (%) | Vendor-normalised narrative coverage |
| --- | --- | --- | --- | --- | --- |
| Change Management and AI Readiness | 21 (27%) | 15 (19%) | 10 (32%) | 11 (34%) | 38% |
| Operational Resource Optimisation | 28 (36%) | 27 (35%) | 9 (29%) | 8 (25%) | 31% |
| Pedagogical Alignment | 34 (44%) | 25 (32%) | 19 (61%) | 20 (63%) | 56% |
| Real-Time Learning Insights | 14 (18%) | 8 (10%) | 10 (32%) | 8 (25%) | 25% |
| Accessible and Equitable Deployment | 21 (27%) | 13 (17%) | 13 (42%) | 12 (38%) | 42% |

*Table B2. Complete sensitivity analysis of narrative coverage - Inductively identified categories*

*Note:* All positive evidence includes scores of 1 and 2 across the complete corpus ($n = 78$), while strong evidence includes only scores of 2. The Microsoft-excluded analysis contains 31 cases. The evidence-rich analysis contains the 32 cases classified as having moderate or high deductive evidence density. Vendor-normalised narrative coverage is the unweighted mean of the within-vendor narrative coverage rates for OpenAI, Anthropic, Microsoft, and Google Cloud.

# Appendix C: List of Cases

Appendix C lists the 78 vendor narratives included in the analytical corpus. Each entry provides the case identifier, vendor, organisation, and official source URL. An asterisk identifies cases cited as illustrative examples in the findings.

| Case ID | Vendor | Organisation/case | Official source URL |
|---|---|---|---|
| OAI-ASU | OpenAI | Arizona State University | Arizona State University personalizes learning and advances research with ChatGPT |
| OAI-ARCO* | OpenAI | Arco Educação | Arco Educação uses GPT-4 to improve teaching and learning in Brazil |
| OAI-SCHOOLAI* | OpenAI | SchoolAI | SchoolAI builds an AI platform that empowers teachers |
| OAI-CONSENSUS | OpenAI | Consensus | Consensus uses GPT-5 and the Responses API to complete weeks of research in minutes |
| ANT-MAGICSCHOOL | Anthropic | MagicSchool | MagicSchool transforms K-12 education for 7 million educators and their students with Claude |
| ANT-PANORAMA | Anthropic | Panorama Education | Panorama empowers K-12 educators with Claude-powered AI tools |
| ANT-SYRACUSE | Anthropic | Syracuse University | How Syracuse University deployed Claude to every student, faculty member, and staff |
| ANT-PRAXIS | Anthropic | Praxis AI | Praxis creates digital twins of professors with Claude |
| ANT-PENSIVE | Anthropic | Pensive | Pensive powers personalized education and AI grading with Claude |
| ANT-DOLLY | Anthropic | Dolly | Dolly helps teachers reclaim their work-life balance with Claude in Amazon Bedrock |
| ANT-RISING* | Anthropic | Rising Academies | Rising Academies’ chatbot tutors reach 150,000+ students across Sub-Saharan Africa with Claude |
| ANT-AMIRA | Anthropic | Amira Learning | Amira uses Claude for individualized conversational reading support |

| Case ID | Vendor | Organisation/case | Official source URL |
| --- | --- | --- | --- |
| ANT-SUPERTEACHER | Anthropic | Super Teacher | Super Teacher creates safe AI tutoring and educational content with Claude |
| ANT-CLASSDOJO | Anthropic | ClassDojo | ClassDojo powers AI teaching assistants with Claude |
| ANT-SOLVELY | Anthropic | Solvely.ai | Solvely.ai powers an AI learning assistant with Claude |
| ANT-STUDYFETCH | Anthropic | StudyFetch | StudyFetch powers its Spark.E AI tutor with Claude |
| ANT-PRATHAM | Anthropic | Pratham International | How Pratham delivers personalized assessment feedback to thousands of students across India with Claude |
| ANT-RILEYBOT | Anthropic | RileyBot / Sphinx AI | RileyBot provides a transparent K-12 learning assistant with Claude |
| MS-BCE* | Microsoft | Brisbane Catholic Education | Brisbane Catholic Education boosts agency and efficiency with Microsoft 365 Copilot \| Microsoft Customer Stories |
| MS-EANI | Microsoft | Education Authority of Northern Ireland | Students excel with EANI's Microsoft Copilot integration \| Microsoft Customer Stories |
| MS-PHYSICSWALLAH | Microsoft | Physics Wallah | Microsoft Research and Physics Wallah team up to enhance AI-based tutoring - Microsoft Research |
| MS-SIKSHANA | Microsoft | Sikshana Foundation | Teachers in India help Microsoft Research design AI tool for creating great classroom content - Microsoft Research |
| MS-HKU | Microsoft | University of Hong Kong | The University of Hong Kong leverages Microsoft 365 Copilot and Copilot Studio to build a more dynamic learning environment \| Microsoft Customer Stories |
| MS-OXFORD | Microsoft | University of Oxford | University of Oxford modernises operations within its IT Services department with Microsoft 365 Copilot \| Microsoft Customer Stories |
| MS-IU-SYNTEA | Microsoft | IU International University of Applied Sciences | IU personalizes learning with Microsoft 365 Copilot \| Microsoft Customer Stories |
| MS-MILPARK | Microsoft | Milpark Education | Milpark Education transforms student support with Dynamics 365 and Microsoft’s Digital Contact Center \| Microsoft Customer Stories |
| MS-PEOPLECERT | Microsoft | PeopleCert Hellas AE | PeopleCert elevates customer experience using Microsoft Copilot Studio and Azure OpenAI \| Microsoft Customer Stories |

| Case ID | Vendor | Organisation/case | Official source URL |
| --- | --- | --- | --- |
| MS-TORRENS | Microsoft | Torrens University | Torrens University leverages generative AI to uplift its online learning experience, saving 20,000 hours and $2.4 million in time and resources - Microsoft Australia News Centre |
| MS-UCB | Microsoft | University of California, Berkeley | UC Berkeley enhances computer science education with Azure OpenAI Service \| Microsoft Education Blog |
| MS-USYD* | Microsoft | University of Sydney | The University of Sydney utilizes the power of Azure OpenAI to allow professors to create their own AI assistants \| Microsoft Customer Stories |
| MS-COQUITLAM | Microsoft | Coquitlam School District | Coquitlam School District partners with Microsoft to build secure infrastructure and enhance data insights with PowerApps and Copilot \| Microsoft Customer Stories |
| MS-DISPRZ | Microsoft | Disprz | Disprz: Reducing training content costs |
| MS-AUBURN | Microsoft | Auburn University | Auburn University empowers thousands of students, faculty, and staff to explore new ways of using AI with Microsoft Copilot \| Microsoft Customer Stories |
| MS-BABSON | Microsoft | Babson College | Empowering the future: Microsoft Copilot and Azure AI helps guide Babson College’s AI-driven journey \| Microsoft Customer Stories |
| MS-BINUS | Microsoft | BINUS University | The Journey of BINUS University in Integrating AI on Campus to Deliver World-Class Education - Source Asia |
| MS-CSUF | Microsoft | California State University, Fullerton | CSUSM modernizes student support with Dynamics 365 Contact Center \| Microsoft Customer Stories |
| MS-WSU | Microsoft | Western Sydney University | Western Sydney University taps into elasticity, efficiency in a few clicks with Azure \| Microsoft Customer Stories |
| MS-PEARSON | Microsoft | Pearson | Pearson empowers language students to learn faster in a natural way with Azure AI capabilities \| Microsoft Customer Stories |
| MS-UOK | Microsoft | University of Kentucky | University of Kentucky sparks campus-wide innovation with Microsoft 365 Copilot \| Microsoft Customer Stories |
| MS-FREIBURG | Microsoft | Educational Foundation Freiburg | Germany's Educational Foundation Freiburg prepares students for the future with generative AI \| Microsoft Customer Stories |
| MS-FULTON | Microsoft | Fulton County Schools | Fulton County Schools transform learning experiences with Microsoft 365 Copilot Chat \| Microsoft Customer Stories |

| Case ID | Vendor | Organisation/case | Official source URL |
| --- | --- | --- | --- |
| MS-KELLEY | Microsoft | Indiana University Kelley School of Business | IU’s Kelley uses Microsoft 365 Copilot to prepare business students for the AI era \| Microsoft Customer Stories |
| MS-IMD | Microsoft | International Institute for Management Development | IMD is shaping the future of learning with Microsoft Azure and Microsoft 365 \| Microsoft Customer Stories |
| MS-MACQUARIE | Microsoft | Macquarie University | Macquarie University students’ exam scores up by nearly 10 per cent thanks to new AI-powered chatbot - Source Asia |
| MS-MARYVIT | Microsoft | Maryvit School | Maryvit School uses PowerSchool PowerBuddy built with Azure OpenAI to boost focus and efficiency \| Microsoft Customer Stories |
| MS-MDC | Microsoft | Miami Dade College | Miami Dade College boosts student pass rates by 15% with Microsoft 365 Copilot \| Microsoft Customer Stories |
| MS-NAGASE | Microsoft | Nagase Brothers | Nagase Brothers adopts Azure OpenAI Service for generative AI that could transform practical English learning \| Microsoft Customer Stories |
| MS-NTNU | Microsoft | National Taiwan Normal University | Reimagining higher education with Azure OpenAI Service \| Microsoft Education Blog |
| MS-NYUST | Microsoft | National Yunlin University of Science and Technology | YunTech’s move to Azure positions the school and its students for continued innovation \| Microsoft Customer Stories |
| MS-SEDUC | Microsoft | SEDUC | Reshaping education with Azure Open AI: How SEDUC is transforming learning and administration in São Paulo \| Microsoft Customer Stories |
| MS-SKEMA | Microsoft | SKEMA Business School | SKEMA Business School is transforming education with Microsoft 365 Copilot \| Microsoft Customer Stories |
| MS-EDCHAT | Microsoft | South Australia Department for Education | EdChat: Pioneering Safe Generative AI in South Australian Classrooms with Azure AI Content Safety \| Microsoft Customer Stories |
| MS-SRISUVIT | Microsoft | Srisuvit School | Visualizing Success: A Math Teacher's Journey to Transform Learning - Source Asia |
| MS-SWINBURNE | Microsoft | Swinburne University of Technology | Swinburne University of Technology leads best-practice digital enablement with a migration to the Azure environment - Source Asia |

| Case ID | Vendor | Organisation/case | Official source URL |
| --- | --- | --- | --- |
| MS-TEC | Microsoft | Tecnológico de Monterrey | The Instituto Tecnológico de Monterrey Speeds Up Attention to Microsoft Azure-Powered Community \| Microsoft Customer Stories |
| MS-TEMASEK | Microsoft | Temasek Polytechnic | Temasek Polytechnic saves 20,000+ man-hours annually by empowering citizen developers with Power Platform \| Microsoft Customer Stories |
| MS-MANCHESTER | Microsoft | University of Manchester | University of Manchester drives value from Microsoft 365 Copilot with emphasis on creative thinking and continuous learning \| Microsoft Customer Stories |
| MS-UT | Microsoft | Universitas Terbuka | Universitas Terbuka enhances distance learning for 100,000 students with Azure AI \| Microsoft Customer Stories |
| MS-UCLA | Microsoft | UCLA Anderson School of Management | AI-powered success—with more than 1,000 stories of customer transformation and innovation \| The Microsoft Cloud Blog |
| MS-UMD | Microsoft | University of Maryland | How one data scientist is pioneering techniques to detect security threats \| Microsoft Security Blog |
| MS-OSLO | Microsoft | University of Oslo | University of Oslo builds GPT-based chat for higher education in 9 weeks with Azure \| Microsoft Customer Stories |
| MS-USF | Microsoft | University of South Florida | The University of South Florida drives innovation and acceleration with Microsoft Copilot \| Microsoft Customer Stories |
| MS-UPGRAD | Microsoft | upGrad Education | upGrad builds a future-ready learning ecosystem with Microsoft \| Microsoft Customer Stories |
| MS-WICHITA | Microsoft | Wichita Public Schools | Wichita Public Schools personalized learning for students using Microsoft Copilot \| Microsoft Customer Stories |
| MS-AS-HLAVKOVA | Microsoft | Základní škola Aš Hlávkova | With Microsoft 365 Copilot, teachers at the Primary School of Aš Czechia prepare for classes 3x faster \| Microsoft Customer Stories |
| GCP-ASU | Google Cloud | Arizona State University / ASU Prep | Arizona State University: Providing the flexibility and efficiency needed to keep research running |
| GCP-UJJI | Google Cloud | UJJI AI | UJJI AI: Multimodal Gen AI and serverless efficiency |
| GCP-BESMART | Google Cloud | BeSmart Campus | BeSmart Campus offers every student a personalized AI tutor |
| GCP-KNOWUNITY | Google Cloud | Knowunity | Knowunity provides a scalable AI companion for students |

| Case ID | Vendor | Organisation/case | Official source URL |
| --- | --- | --- | --- |
| GCP-USU | Google Cloud | Uniformed Services University | Uniformed Services University uses Gemini for research and administration |
| GCP-KSN | Google Cloud | KSN Education | KSN Education democratizes AI-powered personalized tutoring across India |
| GCP-YDUQS | Google Cloud | YDUQS | YDUQS accelerates the student enrollment experience with generative AI |
| GCP-NEUTOPIA | Google Cloud | Neutopia | Neutopia scales adaptive AI-powered learning features |
| GCP-UNSW | Google Cloud | Day of AI Australia / UNSW Sydney | Day of AI Australia: Gamifying AI literacy for the next generation |
| GCP-NTU | Google Cloud | Nanyang Technological University | NTU builds a next-generation student housing chatbot |
| GCP-ICANSTUDY | Google Cloud | iCanStudy | iCanStudy powers proprietary learning products with Gemini |
| GCP-BOYSTOWN | Google Cloud | Boys Town | Boys Town scales behavioral coaching to 100,000+ students annually with Google AI |
| GCP-BARTON | Google Cloud | Barton Peveril Sixth Form College | Barton Peveril supports custom Vertex AI and Gemini agents |

*Table C 1: List of Cases*

## Copyright